\documentclass[article, twocolumn,
   aps, pra,
  amsmath,amssymb,
  longbibliography,
  ]{revtex4-2}
\usepackage{graphicx,color}
\usepackage{amsmath}
\usepackage{natbib}
\usepackage{epsfig}
\usepackage{comment}

\begin{document}

\title{Strongly screened Yukawa fluids: Benchmark thermodynamics and the soft-to-hard interaction crossover}

\author{Sergey Khrapak}\email{Sergey.Khrapak@gmx.de} 
\affiliation{Joint Institute for High Temperatures, Russian Academy of Sciences, 125412 Moscow, Russia}

\author{L{\'e}na{\"ic} Cou\"edel}
\affiliation{Physics and Engineering Physics Department, University of Saskatchewan, 116 Science Place, S7N 5E2 Saskatoon, Saskatchewan, Canada}
\affiliation{CNRS, Aix-Marseille Universit{\'e}, Laboratoire PIIM, UMR 7345, 13397 Marseille cedex 20, France}

\begin{abstract}
The excess energy and pressure of a strongly screened Yukawa fluid (screening parameter $\kappa$ in the range $5\leq \kappa \leq 12$) are calculated using molecular dynamics (MD) simulations. These results are used to verify the accuracy of the variational approach that uses the fluid of hard spheres as a reference system, and a relatively high precision of this method is documented. We also show that the energy and pressure cannot be described by the ion sphere model, which works well at weak screening. The Rosenfeld-Tarazona scaling for the thermal component of excess energy remains applicable but in a slightly modified form compared to the weak screening regime. The effective inverse-power-law exponent is determined. The excess entropy is evaluated from the variational approach and from the MD excess energy data, and a good agreement is demonstrated. These results can be of some interest in the context of complex plasmas and colloidal suspensions as well as for systems in the vicinity of soft-to-hard interaction crossover in general.
\end{abstract}

\date{\today}

\maketitle

\section{Introduction}

The pairwise repulsive Yukawa potential of interaction between electrically charged particles (also known as the screened Coulomb and Debye-H\"uckel potential) is
\begin{equation}\label{Yukawa}
\frac{\phi(r)}{T}=\frac{\Gamma a}{r}\exp\left(-\kappa \frac{r}{a}\right),
\end{equation}
where $\Gamma=Q^2/aT$ is the coupling parameter, $Q$ is the particle charge,  $\kappa = a/\lambda$ is the screening parameter,  $a=(4\pi \rho/3)^{-1/3}$ is the Wigner-Seitz radius, $\rho$ is the number density, and $\lambda$ is the screening length. The temperature $T$ is expressed in energy units ($\equiv k_{\rm B}T$).
This interaction potential is widely used as a reasonable first approximation for actual interactions in complex (dusty) plasmas and colloidal suspensions ~\cite{TsytovichUFN1997,KonopkaPRL2000,FortovUFN,FortovPR,KompaneetsPoP2007,IvlevBook,KhrapakCPP2009,DonkoJPCM2008,KhrapakPRL2008,ShuklaRMP2009,MorfillRMP2009,BonitzRPP2010,KlumovUFN2010,ChaudhuriSM2011,LampePoP2015,KhrapakPoP2010,SemenovPoP2015}. The screening parameter $\kappa$ determines the softness and the range of the interaction. It varies from the very soft and long-range Coulomb potential at $\kappa\rightarrow 0$ (corresponding to the one-component plasma limit) to the hard-sphere limit at $\kappa\rightarrow \infty$. In the context of complex plasmas and colloidal suspensions, the relatively ``soft'' regime, $\kappa\sim {\mathcal O}(1)$, is of particular interest. 

Owing to the purely repulsive nature of the interaction, Yukawa systems exhibit neither a liquid-gas phase transition nor a critical point. The main attention in this case is directed to the fluid-solid phase transition and to the body-centered cubic (bcc) to face-centered cubic (fcc) lattice transition in the solid state~\cite{RobbinsJCP1988,MeijerJCP1991,HamaguchiPRE1997,VaulinaPRE2002,HoyPRE2004}. The existence and location of an ideal glass transition has been discussed~\cite{YazdiPRE2014,CastelloMolecules2021}. More recently, the location of a gas-like to liquid-like (Frenkel) dynamical crossover on the Yukawa system phase diagram has been investigated~\cite{HuangPRR2023,YuPRE2024,XuPRR2026}.

Considerable attention has been devoted to the thermodynamics, collective modes, and transport properties of Yukawa fluids; see Refs. ~\cite{OhtaPRL2000,DonkoPRE2008,DonkoJPCM2008,DaligaultPRE2014,ToliasPRE2014,KhrapakPRE02_2015,KahlertPRR2020,KhrapakPRE09_2024,KrimansPRE2026} for several representative examples. Most of these studies are focused on the weak screening regime $\kappa\lesssim 5$. This is in part because this regime is common for practical applications, especially in complex plasmas~\cite{IvlevBook,FortovPR,ThomasPRL1994,NunomuraPRL2005,KhrapakPRE06_2012}. In addition, accurate benchmark data are available in this domain~\cite{HamaguchiPRE1997}. The stronger screening regime is of fundamental importance because it represents the crossover from soft- and long-range to steep- and short-range interaction. The interaction becomes more nearest-neighbor dominated instead of collective-dominated in plasma-related systems. This situation is more relevant in the context of conventional atomic substances, soft matter, and classical statistical mechanics. The strongly screened regime provides a stringent test for theoretical approximations used in weakly screened regime, because correlations become progressively local, and long-range plasma arguments lose validity.
In colloidal suspensions, the situation with large $\kappa$ is also not particularly uncommon~\cite{LeunissenNature2005,RoyallJCP2006,GapinskiJCP2009}. 
Despite its physical relevance, the reference data available for this regime remain limited.

The purpose of this paper is to report reference data for the internal energy and pressure of Yukawa fluids in the regime \(5 \leq \kappa \leq 12\). Using these data, we assess the accuracy of the variational approach to Yukawa-fluid thermodynamics, which has recently been adopted for the weakly screened regime~\cite{OCP_Variational,Yukawa_Variational}. We demonstrate that the ion-sphere model loses accuracy under strong screening conditions. The Rosenfeld–Tarazona scaling remains meaningful, albeit with an important caveat. We also determine the effective inverse-power-law exponent in this regime.
Thus, the present study extends the availability of accurate numerical data in the strongly screened regime and provides a benchmark to testing the applicability of theoretical approximations developed for weak screening.

\section{MD simulations}

Molecular dynamics simulations of a Yukawa one-component plasma have been performed using HOOMD-blue software~\cite{Anderson2020} for a system of $N = 16384$ particles at a unit number density. 
We take the Yukawa pair interaction potential (\ref{Yukawa}) 
and express the energy and time in units of $Q^2/a$ and $\rho^{-1/3}\sqrt{ma/Q^2}$, respectively.

The particles are initialized on a fcc lattice of $16^3$ unit cells and coupled to a Langevin thermostat at the target temperature $T_c^* = 1/\Gamma$.
For each value of $\Gamma$, the 
equilibration protocol consists of three successive stages: (i) a warm-up 
stage in which the temperature is ramped logarithmically from $T^* = 0.1$ 
down to $T_c^*$ over 30 steps of $N_\text{warmup}=250,000$ iterations each, with a 
high dimensionless drag coefficient $\gamma = 0.01$ and a timestep $\delta t_\text{eq} = 5\times10^{-4}$; 
(ii) a structural relaxation stage of 
$N_\text{relax} = 4\times10^6$ steps at reduced drag $\gamma = 5\times10^{-4}$; 
and (iii) a low-damping fine-equilibration stage of $N_\text{fine} = 8\times10^6$ steps at $\gamma = 5\times10^{-5}$. At each value of $\kappa$, stages (i) and (ii) are performed only for the first (smallest) value of $\Gamma$. For subsequent, larger values, the 
system is considered structurally pre-equilibrated from the previous run, and only stage (iii) is repeated after re-thermalizing the particle momenta at the new $T_c^*$. The production runs of the $N_\text{prod} = 5\times10^5$ steps are then carried out at a finer time step $\delta t_\text{HR} = 5\times 10^{-5}$.
Thermodynamic quantities (kinetic temperature $T$, potential energy $U_\mathrm{pot}$, and pressure $P$) are logged every 50 steps and subsequently non-dimensionalised;
the excess pressure $p_\mathrm{ex} = P/\rho T - 1$ and the reduced excess internal energy $u_\mathrm{ex} = U_\mathrm{pot}/(NT)$ are computed from the final $5\times10^3$ logged frames. Reported values are medians with asymmetric 95\% confidence intervals estimated from the empirical percentiles of the sampled distribution. In the figures presented in this article, the symbol size typically exceeds the error bars. The obtained data for the excess energy and pressure are tabulated in the Appendix.

\section{Variational calculation}

A variational approach based on the Bogoliubov inequality is a convenient method in statistical physics used to estimate the free energy and thermodynamic properties of one many-particle interacting system based on the known properties of another reference system~\cite{HansenBook}. The Bogoliubov inequality is  
\begin{equation}\label{Bogoliubov}
F\leq F_0+\langle H-H_0\rangle_0,
\end{equation}
where $F$ and $F_0$ are Helmholtz free energies of the actual and reference systems, $H$ and $H_0$ are their respective Hamiltonians, evaluated at a given state of the reference system. The hard-sphere (HS) system is often preferred as a reference system because its potential energy is identically zero and some important properties are known analytically to a good approximation (here, we are particularly interested in the entropy and integrals involving the radial distribution function).

For the HS reference system, omitting the contribution of the ideal gas to the free energy and entropy and using the reduced units, we can rewrite Eq.~(\ref{Bogoliubov}) as
\begin{equation}\label{Bogoliubov2}
 f_{\rm ex}\leq -s_{\rm ex}(\eta)+u_{\rm ex}(T,\eta), 
\end{equation}
where $f_{\rm ex}=F_{\rm ex}/NT$, $u_{\rm ex}=U_{\rm ex}/NT$ and $s_{\rm ex}=S_{\rm ex}/Nk_{\rm B}$, $N$ is the number of particles, $\eta=\pi \rho\sigma^3/6$ is the packing fraction, $\sigma$ is the HS diameter, and the subscript ``ex'' means the excess -- above ideal gas -- contribution. In deriving Eq.~(\ref{Bogoliubov2}) we used the thermodynamic identity $f_{\rm ex}=u_{\rm ex}-s_{\rm ex}$, took into account that the excess energy of the HS system is identically zero, and that the kinetic energies appearing in Hamiltonians $H$ and $H_0$ cancel out. The excess energy is 
\begin{equation}\label{uex}
u_{\rm ex}(T,\eta) =  \frac{2\pi \rho}{T} \int g_0(r;\eta)\phi(r)r^2dr ,  
\end{equation}
where $g_0(r;\eta)$ is the radial distribution function (RDF) of the HS system. Note that $s_{\rm ex}(\eta)$ and $g_0(r;\eta)$ are interrelated via an appropriate equation of state of the HS system. The RHS of Eq.~ (\ref{Bogoliubov2}) depends on the packing fraction $\eta$, which is treated as a variational parameter. Minimizing the RHS with respect to $\eta$ yields the best estimate of the free energy of the system under study.  

The application of the variational approach to one-component plasma and Yukawa systems has some history~ \cite{JonesJCP1971,RossPRA1974,StroudPRA1976,deWittPLA1979,FaussurierPRE2003}.
Recently, we have demonstrated that among various possibilities in choosing $s_{\rm ex}(\eta)$ and $g_0(r;\eta)$, an analytical RDF of the conventional Percus--Yevick (PY) theory~\cite{Wertheim1963,Thiele1963} combined with the {\it virial} (pressure) route to entropy yields particularly accurate results of variational calculations~\cite{OCP_Variational,Yukawa_Variational}. Moreover, we have shown that the application of the variational approach is wider than just thermodynamical properties. For example, instantaneous elastic moduli and related sound velocities can be estimated from the very same approach~\cite{Yukawa_ElasticModuli}.  

In practice, for a given state point ($\kappa$, $\Gamma$), we first calculate the effective packing fraction $\eta$ using the variational procedure. Then we can evaluate the excess energy from Eq.~(\ref{uex}), using analytical properties of the integrals involving $g_0(r,\eta)$ and the screened Coulomb potential. In the same way, we calculate other quantities that contain integrals of $g_0(r,\eta)$. The excess entropy is given by $s_{\rm ex}(\eta)$. A minor correction has been proposed to improve the agreement with available numerical data (see below). For further details, see Ref.~\cite{Yukawa_Variational}.   

In general, variational approach has demonstrated relevance and good accuracy at weak and moderate screening $\kappa\leq 5$. Here we will verify its applicability at stronger screening, up to $\kappa=12$. 

\section{Results}

\subsection{Accuracy of variational calculation}

\begin{figure*}[htbp]
\includegraphics[width=12cm]{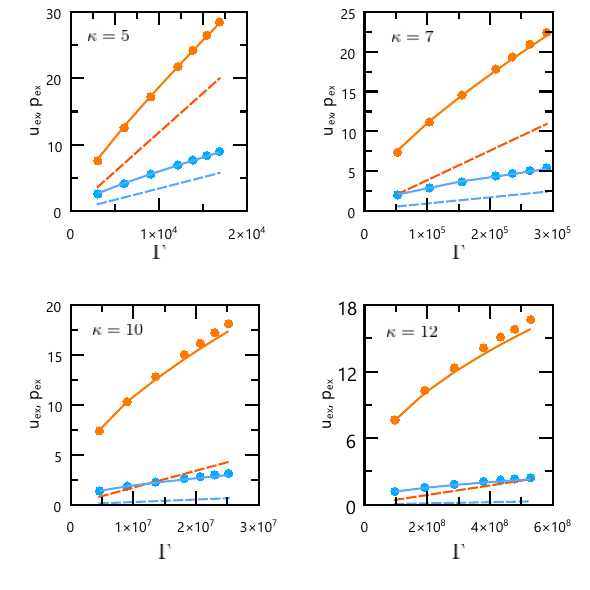}
\caption{(Color online) Excess energy (blue) and excess pressure (orange) of the Yukawa fluid as evaluated from MD simulation (dots) and calculated using variational procedure (solid curves). The dashed curves correspond to ISM expressions of Eqs.~(\ref{uISM}) and (\ref{pISM})  The values of $\kappa$ is indicated in each figure.}
\label{Fig1}
\end{figure*}

In figure~\ref{Fig1} we show a comparison between the results from MD simulations and the variational calculation for investigated regimes of $\kappa=5$, 7, 10 and 12. The figure shows the dependence of the excess energy $u_{\rm ex}$ and the excess pressure $p_{\rm ex}$ on the coupling parameter $\Gamma$. On the scale of this figure the agreement is reasonably good for both quantities.

\begin{figure}[htbp]
\includegraphics[width=0.80\columnwidth]{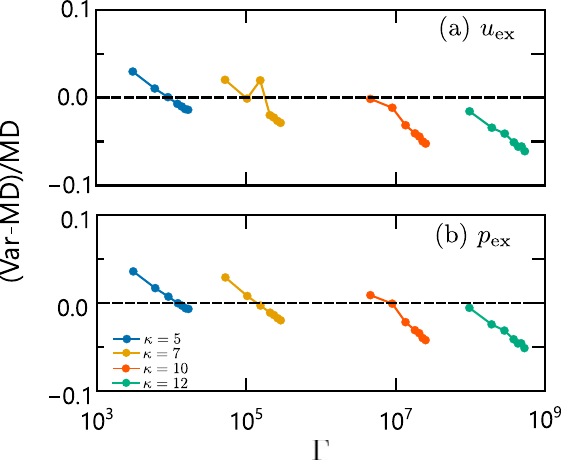}
\caption{(Color online) Relative accuracy of the variational calculation expressed as $({\rm Var}-{\rm MD})/{\rm MD}$ as a function of $\Gamma$. (a) excess energy, (b) excess pressure. }
\label{FigAccuracy}
\end{figure}

To quantify the level of accuracy, we plot the relative deviation between the variational calculations and the MD results $({\rm Var}-{\rm MD})/{\rm MD}$, in Fig.~\ref{FigAccuracy}. As seen in the figure, the variational approach typically overestimates the MD results at lower values of $\Gamma$ and underestimates them at higher values of $\Gamma$. The only exception is the case $\kappa=12$, for which the variational approach underestimates the MD results throughout the investigated range. However, for all all cases considered, the relative deviations remain below approximately 5\%. This level of agreement demonstrates that the variational approach provides a remarkably accurate description of the thermodynamics, especially in view of its simplicity.

\subsection{Ion sphere model}

The excess energy from PY theory evaluated at an unphysical packing fraction $\eta=1$ has a very special meaning for the thermodynamics of fluids. It describes the so called fluid Madelung energy~\cite{RosenfeldPRE2000}. This is the component of energy that does not depend on temperature (analog of the solid Madelung energy) and can therefore be referred to as the ``cold'' energy.

At weak screening, this fluid Madelung energy provides a dominant contribution to the excess energy of the Yukawa fluid. The remaining thermal contribution is small and, in addition, has a universal temperature scaling. This greatly simplifies the evaluation of the total excess energy. 

The explicit expression for the fluid Madelung energy is~\cite{RosenfeldPRE2000} 
\begin{equation}\label{uISM}
u_{\rm M}(\kappa,\Gamma)=\frac{\kappa(\kappa+1)\Gamma}{(\kappa+1)+(\kappa-1)e^{2\kappa}}
\end{equation}
The corresponding cold contribution to the excess pressure is~\cite{KhrapakPoP2014} 
\begin{equation}\label{pISM}
p_{\rm M}(\kappa,\Gamma)=\frac{\kappa^4\Gamma}{6[\kappa\cosh(\kappa)-\sinh(\kappa)]^2}.
\end{equation}
Interestingly, the same results can be obtained within the ion sphere model (ISM) using a purely electrostatic consideration~\cite{KhrapakPoP2014}.


The excess energies and pressures calculated by the ISM expressions of  Eqs.~(\ref{uISM}) and (\ref{pISM}) are shown in Fig.~\ref{Fig1} by dashed curves. We see that at $\kappa=5$ the ISM approach is already grossly inaccurate, consistent with the observation made in Ref.~\cite{KhrapakPoP2014}. As $\kappa$ increases, the ISM approach becomes completely irrelevant. Note that as $\kappa$ increases, the limit of hard sphere interaction is approached. In this limit, the excess energy of the Yukawa fluid should vanish as the HS excess energy is identically zero. However, the excess pressure is not zero. The compressibility factor of the HS fluid at the freezing point evaluated with the Carnahan-Starling equation of state~\cite{CarnahanJCP1969} reaches the value $Z=1+p_{\rm ex}\simeq 12.30$~\cite{Pieprzyk2019,OCP_Variational} and we expect that this limit is smoothly approached as $\kappa\rightarrow \infty$. In this regime, the contribution to excess pressure from the Yukawa interaction beyond the screening length becomes just a perturbation to that of the HS fluid. We see that even for $\kappa=12$, this contribution remains substantial.

\subsection{RT scaling}

 A simple practical approach now known as the Rosenfeld-Tarazona (RT) scaling was proposed in Ref.~~\cite{RosenfeldMolPhys1998}. There, a unified analytical description of classical bulk solids and fluids, predicting important features of their equations of state and freezing
conditions was put forward. In particular, it was demonstrated that high density expansions for the potential energy of the fluid should be dominated by a fluid Madelung energy [Eq.~(\ref{uISM})] with a thermal correction $\propto T^{3/5}$. Mathematically, the essence of RT scaling can be expressed as
\begin{equation}\label{RT1}
u_{\rm th}\simeq \alpha(\rho)\left(\frac{T}{T_{\rm fr}}\right)^{-2/5},
\end{equation}
where $u_{\rm th}$ is the thermal correction (i.e. the temperature-dependent term) to the excess energy per particle in units of system temperature $T$, 
\begin{equation}\label{uth}
u_{\rm th}=u_{\rm ex}-u_{\rm M}.    
\end{equation}
The temperature is scaled by the freezing temperature 
$T_{\rm fr}$, which is close to the melting temperature for the weakly screened Yukawa system, $T_{\rm fr}\simeq T_{\rm m}$~\cite{HamaguchiPRE1997,HynninenPRE2003}. The prefactor $\alpha(\rho)$ is a density- and system-dependent parameter. For the Yukawa fluid in the weakly screened regime, a single constant $\alpha\sim 3$ is often appropriate~\cite{RosenfeldPRE2000}.

RT scaling has proven quite helpful in constructing a simple practical equation of state of weakly screened Yukawa fluids with $\kappa\leq 5$~\cite{KhrapakPRE02_2015,KhrapakJCP2015}. Moreover, RT scaling is applicable beyond the Yukawa fluid~\cite{IngebrigtsenJCP2013}, although sometimes generalized RT scaling is more appropriate~\cite{KhrapakPOF11_2024}. 
Thus, it is instructive to verify how the RT scaling works at the crossover between soft and steep interactions.

\begin{figure}[htbp]
\includegraphics[width=0.8\columnwidth]{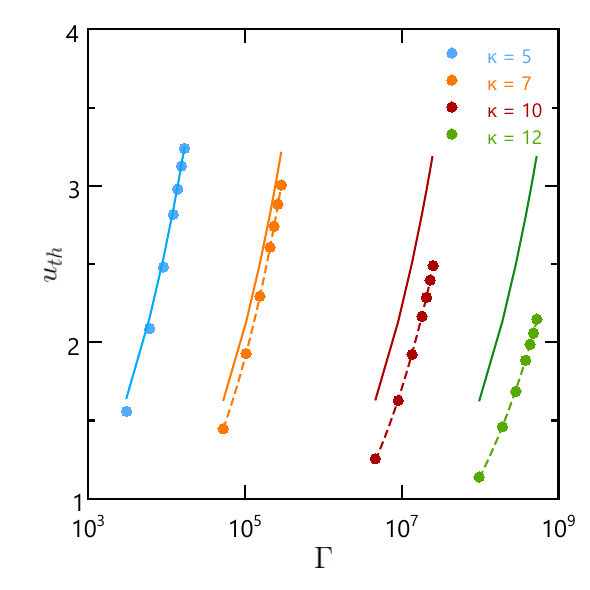}
\caption{(Color online) Thermal component of the excess energy, $u_{\rm ex}-u_{\rm M}$, as a function of $\Gamma$ for four values of $\kappa$. The dots correspond to the results from MD simulation. The solid curves correspond to the original RT scaling of the form $u_{\rm th}=3.1(\Gamma/\Gamma_{\rm m})^{2/5}$. The values of $\Gamma_{\rm m}$ are summarized in Sec.~\ref{Sec_S}. The dashed curves are fits using Eq.~(\ref{RTfit}). The fit parameters $c$ and $b$ are summarized in Tab.~\ref{Tab1}.}
\label{FigRT}
\end{figure}

The dependence of the thermal component of excess energy on the coupling parameter $\Gamma$ is plotted in Fig.~\ref{FigRT} for $\kappa$ values from 5 to 12. We observe that at $\kappa=5$, the original RT scaling is applicable. At stronger screening, considerable deviations are observed, in particular with respect to $u_{\rm th}$ near the fluid-solid phase transition. 
We have fitted the MD data for $\kappa = 7$, 10 and 12 using the functional form 
\begin{equation}\label{RTfit}
u_{\rm th}=c\Gamma^b.    
\end{equation}
This form would correspond to the original RT scaling for $c\simeq 3/\Gamma_{\rm m}^{2/5}$ and $b=2/5$.
The fitted parameters $c$ and $b$ are summarized in Tab.~\ref{Tab1}. We observe that the exponent $b$ remains close to $\simeq 0.4$ ($\simeq 2/5$). This means that the RT scaling applies in this case. However, the prefactor $\alpha$ can deviate (decrease) from the conventional weakly screening value of $\alpha\approx 3$, see the last column in Tab.~\ref{Tab1}.   

\begin{table}[htbp]
\caption{\label{Tab1} Fitting parameters $b$ and $c$ in Eq.~(\ref{RTfit}) for the thermal component of excess energy of the Yukawa fluid for $\kappa = 7$, 10, and 12. For $\kappa=5$ the original variant of RT scaling is reasonably accurate as shown in Fig.~\ref{FigRT}. The last row shows effective $\alpha$ values estimated from $\alpha = c\Gamma_{\rm m}^{b}$.}
\begin{ruledtabular}
\begin{tabular}{crrr}
$\kappa$ & 7 & 10 & 12   \\ \hline
$c$ & 0.01366 & 0.00243 & 0.00112  \\
$b$ & 0.42872 & 0.40647 & 0.37619  \\
$\alpha$ & 2.89 & 2.39 & 2.08 \\
\end{tabular}
\end{ruledtabular}
\end{table}

\subsection{Effective IPL exponent}

A useful approach to quantify how soft or steep a repulsive interaction potential actually is, is to map it onto the inverse-power-law (IPL) potential. In this way, an effective IPL exponent and related softness measures can be introduced. For an IPL potential $\phi(r)\propto r^{-n}$ the (local) IPL exponent is exactly $n$. For other potentials, an effective $r$-dependent IPL exponent can be estimated using derivatives of the potential as~\cite{BaileyJCP2008,VeldhorstPoP2015}
\begin{equation}
n_p(r)=-r\frac{\phi(r)^{(p+1)}}{\phi(r)^{(p)}}-p,    
\end{equation}
where $\phi^{(p)}(r)$ is the $p$-th derivative of the interaction potential. For the IPL potential, this definition returns the correct result $n_p(r)\equiv n$ for all $p$ and $r$. Since the equilibrium structure and many thermodynamic properties of simple liquids are determined primarily by interactions within the first coordination shell~\cite{ToxvaerdJCP2011} (i.e., around the mean intermolecular separation $\Delta=\rho^{-1/3}$), the effective IPL exponent $n_p(\Delta)$ usually provides a useful information. The parameter $n_0(\Delta)$ was previously used to unify freezing transition points in Yukawa and IPL models~\cite{KhrapakPRL2009}. A generalized softness parameter $s=1/n_1(\Delta)$ was used to develop a concept of a ''universal melting curve''~\cite{KhrapakJCP2011_3} and locate the fcc-bcc-fluid triple point in various model systems~\cite{KhrapakEPL2012}. Other studies suggested that $n_2(\Delta)$ may be a more appropriate choice for the effective IPL exponent~\cite{BaileyJCP2008,VeldhorstPoP2015}.  

Here, we propose an integral measure for the effective IPL exponent based on the relation between the excess energy and the pressure. The excess energy  $u_{\rm ex}$ can be expressed using the radial distribution function $g(r)$ and $\phi(r)$ from the energy equation~\cite{HansenBook}
\begin{equation}\label{energy}
u_{\rm ex} = \frac{2\pi\rho}{T}\int_0^{\infty}r^2\phi(r)g(r)dr.    
\end{equation}
Similarly  $p_{\rm ex}$ can be expressed using $g(r)$ and $\phi'(r)$ from the pressure equation (virial theorem)~\cite{HansenBook}
\begin{equation}\label{pressure}
p_{\rm ex} = -\frac{2\pi\rho}{3T}\int_0^{\infty}r^3\phi'(r)g(r)dr. 
\end{equation}
For the IPL potential, an obvious identity emerges: $p_{ex}=(n/3)u_{\rm ex}$. For a non-IPL potential, the effective integral IPL exponent, $n_{\rm int}$, can be determined from 
\begin{equation}\label{int_n}
\frac{n_{\rm int}}{3}=\frac{\partial p_{\rm ex}}{\partial u_{\rm ex}}.
\end{equation}
Here it is assumed that over the relevant range of thermodynamic states the relation between pressure and energy is approximately linear, $p_{\rm ex}\simeq (n_{\rm int}/3)u_{\rm ex}+{\rm const}$ and hence the slope defines the effective exponent via Eq.~(\ref{int_n}). The use of the derivative rather than simply the ratio $p_{\rm ex}/u_{\rm ex}$ is important. A part of the interaction may contribute an approximately constant background term to the pressure-energy relation. Such a contribution changes the value of ${\rm const}$ but not the slope.

\begin{figure}[htbp]
\centering
\includegraphics[width=0.80\columnwidth]{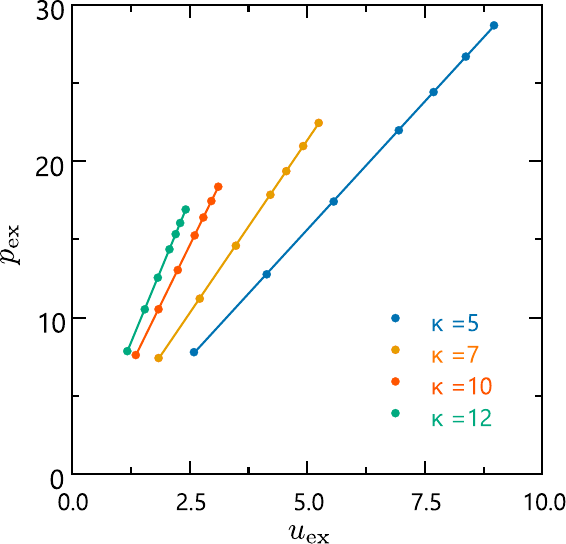}
\caption{(Color online) Excess pressure $p_{\rm ex}$ as a function of the excess energy $u_{\rm ex}$ for state points investigated. The dots represent the MD results. The solid lines correspond to linear fits. } 
\label{FigPU}
\end{figure}

\begin{figure}[htbp]
\includegraphics[width=0.80\columnwidth]{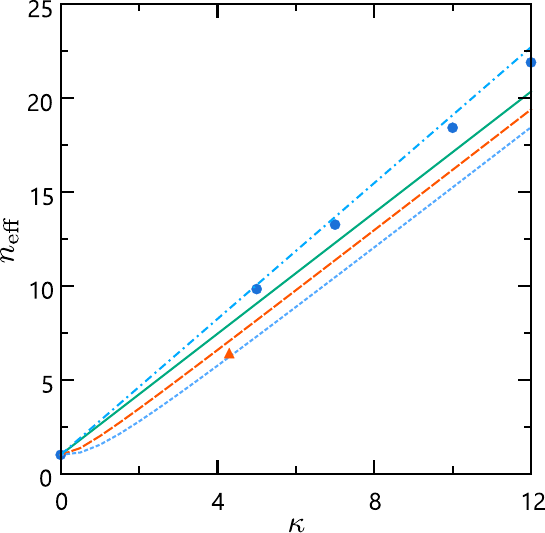}
\caption{(Color online) Effective IPL exponent of the strongly screened Yukawa fluid evaluated from Eq.~(\ref{int_n}) as a function of $\kappa$ (blue dots). The green solid, orange dashed, and blue dotted lines correspond to $n_0(\Delta)$,  $n_1(\Delta)$, and  $n_2(\Delta)$, respectively. The blue dash-dotted line corresponds to $n_0(\Delta_{\rm fcc})$. The solid triangle corresponds to a state point studied in Ref.~\cite{VeldhorstPoP2015}. } 
\label{Figneff}
\end{figure}

In figure~\ref{FigPU} we plot the excess pressure versus the excess energy obtained from the MD simulations (by construction, our thermodynamic path is along an isochore). The dots represent the MD results; The solid curves correspond to linear fits (the pronounced linearity is suggestive of IPL-like behavior of the Yukawa potential). From the slopes of these curves, we determine the integral IPL exponents using Eq.~(\ref{int_n}). The results are plotted in Fig.~\ref{Figneff}, together with the definitions $n_0(\Delta)$,  $n_1(\Delta)$, and  $n_2(\Delta)$. Our integral measure is closer to  $n_0(\Delta)$ and this has a clear physical explanation. For very steep short-range interactions (the limit we are approaching as $\kappa$ increases), the contribution from the nearest neighbors (first coordination shell) dominates. In this case, we have $g(r)\sim \delta(r-\Delta)$ to a good approximation. Substituting this into Eqs.~(\ref{energy}) and (\ref{pressure}) we immediately obtain $n_{\rm int}\simeq 1+\Delta/\lambda = n_0(\Delta)$ for the Yukawa interaction potential. Moreover, some improvement can be expected if we take a solid-like value for interparticle separation in a dense fluid. For large $\kappa$, fcc lattice represents the stable solid phase of the Yukawa system. The nearest-neighbor separation is $\Delta_{\rm fcc}\simeq 1.8094 a$~\cite{KhrapakPoP2014}. The dashed-dotted line corresponds to $n_0(\Delta_{\rm fcc})$ and this line is the closest one to our MD data, although some overestimation is present at large $\kappa$. The solid triangle corresponds to the state point studied in Ref.~\cite{VeldhorstPoP2015}. As documented in Fig. 1 from~\cite{VeldhorstPoP2015}, the density-scaling exponent obtained from the correlation between virial and potential energy instantaneous fluctuations at a given state point $\kappa\simeq 4.30$ and $\Gamma= 2690$ is $\gamma\simeq 2.14$. This would correspond to $n=6.42$ for the IPL potential and can be considered as another useful measure of the effective IPL exponent. This effective IPL exponent is well described by $n_2(\Delta)$, but appears to be lower than our measured $n_{\rm int}$. This discrepancy is not very surprising because, in general, the density-scaling exponent $\gamma$ does not coincide with $n_{\rm int}/3$, although the two become identical for an IPL potential. Note also that in contrast to $n_p(\Delta)$, which characterizes the local steepness of the interaction potential at the characteristic separation $\Delta$, $n_{\rm int}$ is a structure-weighted, integral measure that incorporates contributions from a range of interparticle separations. 

\subsection{Excess entropy}\label{Sec_S}

The reduced excess entropy is related to the thermal component of the excess energy via a differential equation~\cite{RosenfeldPRE2000,KhrapakPRE09_2024}
\begin{equation}
 \frac{\partial s_{\rm ex}}{\partial \Gamma}=-\frac{u_{\rm th}}{\Gamma}+\frac{\partial u_{\rm th}}{\partial\Gamma}. 
\end{equation}
Adopting a generalized RT scaling of the form of Eq.~(\ref{RTfit}) in the vicinity of the melting point, we get
\begin{equation}\label{sex}
 s_{\rm ex}(\Gamma)=  s_{\rm ex}(\Gamma_{\rm m})-c\left(1-\frac1b\right)\left(\Gamma_{\rm m}^b-\Gamma^b\right).  
\end{equation}
Here we have two unknown parameters, $s_{\rm ex}(\Gamma_{\rm m})$ and $\Gamma_{\rm m}$. The excess entropy at freezing has a quasi-universal value $s_{\rm ex}(\Gamma_{\rm m})\simeq -4.0$. This was pointed out by Rosenfeld~\cite{RosenfeldPRE2000} and confirmed for Yukawa fluids with $\kappa\leq 5$~\cite{KhrapakPRE09_2024}. Recent results for IPL fluids with variable IPL exponent indicate that  $s_{\rm ex}(\Gamma_{\rm m})\simeq -4.0$ applies at least up to $n\simeq 18$~\cite{HeyesJCP2025}. Therefore, we adopt this approximation here. The coupling parameter at the fluid-solid phase transition, $\Gamma_{\rm m}$, is known for $\kappa=5$~\cite{HamaguchiPRE1997}. Our best estimates for $5\leq \kappa\leq 10$ have been tabulated in Ref.~\cite{Yukawa_Variational}. These are based on a variational approach combined with the assumption that as $\kappa$ increases, the effective packing fraction at freezing should approach that of a true HS system, $\eta_{\rm fr}\simeq 0.492$~\cite{Pieprzyk2019}. In particular, we get $\Gamma_{\rm m}\simeq 264800$ for $\kappa=7$ and  $\Gamma_{\rm m}\simeq 2.3\times 10^7$ for $\kappa=10$~\cite{Yukawa_Variational}. With the same approach, we have obtained $\Gamma_{\rm m}\simeq 4.9\times 10^8$ at $\kappa=12$. This allows us to estimate the excess entropy for the state points investigated in this work.

\begin{figure}[htbp]
\centering
\includegraphics[width=0.80\columnwidth]{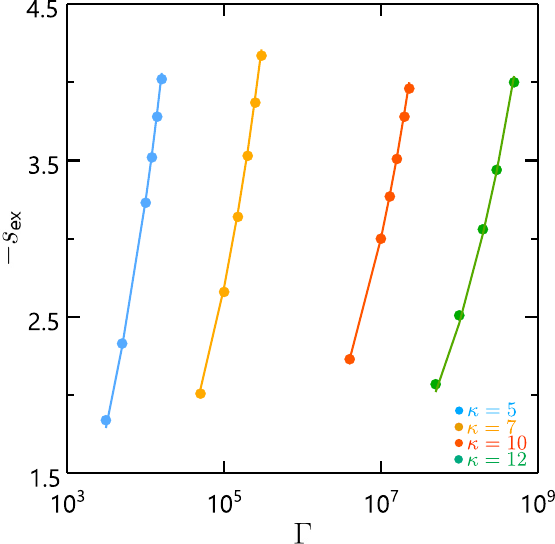}
\caption{(Color online) Negative excess entropy $-s_{\rm ex}$ of the strongly screened Yukawa fluid as a function of the coupling parameter $\Gamma$. The dots correspond to the results of virial calculation. The solid curves are calculated from the fits to the thermal component of the internal energy (see the text). } 
\label{FigEntropy}
\end{figure}

An alternative is to use the variational approach. Previously, we have shown that adding an empirical correction term $+\eta$ to the expression of the virial entropy of the HS fluid brings the calculated entropy of the Yukawa fluid into relatively good agreement with known results at $\kappa\leq 5$~\cite{Yukawa_Variational}. Moreover, the agreement improves as $\kappa$ increases. The excess entropy is then
\begin{equation}\label{sex_new}
  s_{\rm ex}^{\rm Y}= -2\ln(1-\eta)-\frac{6\eta}{1-\eta}+\eta.
\end{equation}
The correction term resembles the procedure discussed by Ross~\cite{RossPRA1973,RossPRA1974}, but is applied here after the minimization procedure. Since excess energy and pressure are reproduced well with the variational approach for $\kappa > 5$, we can expect the same for excess entropy. 

The results of our calculation are shown in Fig.~\ref{FigEntropy}. Here, the negative excess entropy is plotted as a function of $\Gamma$ for the four values of $\kappa$ investigated. As usually, higher values of $\Gamma$ correspond to higher values of $\kappa$. The dots denote the results of the variational calculation. The solid lines correspond to Eq.~(\ref{sex}) with the approximations discussed for $s_{\rm ex}(\Gamma_{\rm m})$ and $\Gamma_{\rm m}$. The consistency between these two approaches is remarkable. The relative deviations do not exceed a few percent and in most cases are about 1\% or less. The close agreement between two largely independent calculations provides strong evidence for the accuracy of these results.

\section{Conclusion}

The strongly screened regime of repulsive Yukawa potential represents the crossover from the soft and relatively long-range interaction to steep and short range interaction. Although important properties of the Yukawa fluid are modified at this crossover, some approaches remain adequate even in this regime. Our main finding is that the variational approach, with the HS fluid used as a reference system, remains adequate. It can be used to evaluate the energy, pressure, and entropy of the system. The ion sphere model does not provide a dominant contribution to the thermodynamic quantities such as energy and pressure. Moreover, the static (cold) contribution is not a dominant contribution as in the case of the weakly screening regime. The thermal contribution becomes increasingly important as $\kappa$ increases. Importantly, the Rosenfeld-Tarazona scaling $u_{\rm th}\propto \Gamma^{2/5}$ holds approximately, but the magnitude of $u_{\rm th}$ at the fluid-solid phase transition drops below its quasi-universal ($\simeq 3.0$) value in the weakly screened regime. The effective IPL exponent based on the pressure-energy relation is best described by $n_{\rm eff}=|\partial\ln\phi(r)/\partial\ln r|_{r=\Delta_{\rm fcc}}$ in the regime considered.     

The crossover between soft and steep interactions can be characterized by the condition $\phi(\Delta)/T\sim 1$ in the vicinity of the fluid-solid phase transition. In this case, the system is not strongly coupled according to the standard definition but is nonetheless strongly correlated (in the extreme HS case $\phi(\Delta)/T\equiv 0$ everywhere). For the IPL potential, this crossover is expected for $n\sim 30$~\cite{BrazhkinPRE2012,KhrapakSciRep2017,KhrapakPRE05_2021}. For $\kappa =12$ and $\Gamma_{\rm m}\simeq 4.9\times 10^8$ we get  $\phi(\Delta)/T\simeq 1.2$, which indicates that we have indeed approached such a crossover in the Yukawa fluid. 

\begin{acknowledgments}
LC acknowledges support from the Natural Sciences
and Engineering Research Council of Canada (NSERC),
Grant No. RGPIN-2025-05757, from the ANR –
FRANCE (French National Research Agency) for its
financial support of the SARDINE project ANR-23-CE30-0025 and from the french government under the
France 2030 investment plan, as part of the Initiative
d'Excellence d'Aix-Marseille Université - AMX-22-RE-AB-034.
\end{acknowledgments}

The authors declare no conflict of interest.

The data supporting the findings of this study are available within the article and are tabulated in the Appendix. 

\appendix
\section{MD results}
\label{Appendix}

Table~\ref{Table2} reports the reduced excess energies and pressures at different ($\kappa$,$\Gamma$) state points of the Yukawa fluid, as obtained from MD simulations performed in this work.

\begin{table*}[h]
	\centering
	\small
	\caption{Reduced excess energy $u_{\rm ex}$ and pressure $p_{\rm ex}$ of the Yukawa fluid evaluated using MD simulations for various coupling ($\Gamma$) and screening ($\kappa$) parameters.}
	\label{Table2}
		\begin{tabular}{l r r r r r r r}\hline\hline
		\multicolumn{8}{c}{ $\kappa=5.0$}\\ \hline
		$\Gamma$ & $3.08\times 10^3$ & $6.07\times 10^3$ & $9.10\times 10^3$ & $1.22\times 10^4$ & $1.39\times 10^4$ & $1.55\times 10^4$ & $1.69\times 10^4$  \\
		$u_{\mathrm{ex}}$ & 2.61 & 4.16 & 5.58 & 6.96 & 7.70 & 8.39 & 8.99\\
		$p_{\mathrm{ex}}$ & 7.57 & 12.55 & 17.20 & 21.75 & 24.20 & 26.46 & 28.46\\\hline\hline
		\multicolumn{8}{c}{ $\kappa=7.0$}\\\hline
		$\Gamma$  & $5.27\times 10^4$ & $1.03\times 10^5$ & $1.55\times 10^5$ & $2.09\times 10^5$ & $2.36\times 10^5$ & $2.64\times 10^5$ & $2.91\times 10^5$  \\
		$u_{\mathrm{ex}}$ & 1.86 & 2.73 & 3.50 & 4.23 & 4.57 & 4.93 & 5.26 \\
		$p_{\mathrm{ex}}$ & 7.20 & 10.99 & 14.38 & 17.63 & 19.14 & 20.75 & 22.23 \\\hline\hline
		\multicolumn{8}{c}{ $\kappa=10.0$}\\\hline
		$\Gamma$ & $4.60\times 10^6$ & $9.02\times 10^6$ & $1.36\times 10^7$ & $1.81\times 10^7$ & $2.07\times 10^7$ & $2.30\times 10^7$ & $2.52\times 10^7$\\
		$u_{\mathrm{ex}}$ & 1.37 & 1.85 & 2.26 & 2.62 & 2.81 & 2.98 & 3.12\\
		$p_{\mathrm{ex}}$ & 7.39 & 10.32 & 12.82 & 15.04 & 16.18 & 17.23 & 18.15\\\hline\hline		
		\multicolumn{8}{c}{ $\kappa=12.0$}\\\hline
		$\Gamma$ & $9.71\times 10^7$ & $1.92\times 10^8$ & $2.86\times 10^8$ & $3.80\times 10^8$ & $4.34\times 10^8$ & $4.79\times 10^8$ & $5.30\times 10^8$ \\
		$u_{\mathrm{ex}}$ & 1.19 & 1.56 & 1.84 & 2.09 & 2.22 & 2.31 & 2.43 \\
		$p_{\mathrm{ex}}$ 	& 7.64 & 10.31 & 12.34 & 14.15 & 15.12 & 15.83 & 16.69  \\\hline\hline		
		\end{tabular}
\end{table*}

\bibliography{SE_Ref}

\end{document}